\documentclass[conference,letterpaper]{IEEEtran}
\usepackage[utf8]{inputenc}
\usepackage[T1]{fontenc}
\usepackage{url}
\usepackage{cite}
\usepackage[cmex10]{amsmath}
\usepackage{amssymb}
\usepackage{graphicx}
\newtheorem{theorem}{Theorem}
\newtheorem{proposition}{Proposition}
\newtheorem{lemma}{Lemma}
\newtheorem{corollary}{Corollary}
\newtheorem{remark}{Remark}
\newcommand{\R}{\mathbb{R}}

\newcommand{\E}{\mathbb{E}}
\newcommand{\Prob}{\mathbb{P}}
\newcommand{\esssup}{\operatorname*{ess\,sup}}
\newcommand{\Lf}{\mathcal{L}}

\ifdefined{/Title (Uniform Noise Minimises Maximal Leakage under an Absolute-Moment Budget: A Hartley-Type Law) /Author (Joonas P\string\344\string\344kk\string\366nen)}\fi
\begin{document}
\title{Uniform Noise Minimises Maximal Leakage under an Absolute-Moment Budget: A Hartley-Type Law}

\author{%
  \IEEEauthorblockN{Joonas P\"a\"akk\"onen}
  \IEEEauthorblockA{Dalarna University\\
                    Borl\"ange, Sweden\\
                    Email: jpa@du.se}}

\maketitle

\begin{abstract}
Consider the additive channel $Y=X+N$ whose input is confined to an interval of length $\ell$ and whose noise $N$ is independent of $X$ and satisfies $\E|N|\le c$. In channel coding the noise is given and the input is designed. We reverse the roles: the input support is given and the noise law is designed to make the output as uninformative as possible, as measured by maximal leakage, the logarithm of the factor by which observing $Y$ multiplies the probability of guessing $X$. For a uniform input this factor is the limit of the multiplicative one-guess gain at vanishing resolution. We show that it is at least $1+\ell/(4c)$ for every noise distribution, with equality if and only if $N$ is uniform on $[-2c,2c]$. The minimal maximal leakage is thus $\log_2(1+\ell/(4c))$ bits, whereas Gaussian and Laplace noise with the same first moment give $\log_2(1+\ell/(\pi c))$ and $\log_2(1+\ell/(2c))$; $r$-th moment and variance constraints are also treated. The proof combines a level-set bound valid for arbitrary noise densities with an elementary peak--moment inequality. The closed form coincides with Hartley's rule, and we explain why this is an analogy with reversed goals rather than a capacity result.
\end{abstract}

\section{Introduction}
We study the scalar additive channel
\[
Y=X+N,
\]
with input $X$ confined to an interval of length $\ell$ and noise $N$ independent of $X$. Classically the noise law is fixed and the input law is optimised: Shannon's formula and Hartley's rule count the input levels that the channel can carry~\cite{Hartley28,RM14}, and worst-noise results identify the noise that minimises capacity, e.g., Gaussian noise under a covariance constraint~\cite{DC01}. We study the opposite design problem. The input support is fixed, the noise law is chosen subject to a first-moment constraint $\E|N|\le c$, the mean absolute distortion $\E|Y-X|$, and the goal is to make $Y$ as uninformative about $X$ as possible. Which noise law is optimal, and what is the minimum?

We measure informativeness operationally, by the success of a single guess. For a discrete input this is the Bayes vulnerability, and the ratio of posterior to prior success is the multiplicative Bayes leakage~\cite{Smith09,QIFbook}. A continuous input cannot be guessed exactly, so we let the adversary guess $X$ to resolution $\ell/k$, i.e., name one of $k$ equal bins. Proposition~\ref{prop:op} shows that the ratio of posterior to prior success then increases, as the resolution is refined, to
\begin{equation}\label{eq:L}
L(f)=\int_{\R}\esssup_{x\in[0,\ell]} f(y-x)\,dy ,
\end{equation}
where $f$ is the noise density, and that $\log L(f)$ (logarithms in base~$2$ throughout) is the maximal leakage~\cite{IWK20} from $X$ to $Y$. We call $L(f)$ the \emph{leakage factor} and write $\Lf(\nu)=\log_2 L(\nu)$ for the leakage in bits. Our main result (Theorem~\ref{thm:main}) is that every mask with $\E|N|\le c$ has $L(\nu)\ge 1+\ell/(4c)$, with equality only for $N\sim U[-2c,2c]$:
\begin{equation}\label{eq:main}
\Lf^*(\ell,c)=\log_2\Bigl(1+\frac{\ell}{4c}\Bigr)\ \text{bits}.
\end{equation}

\emph{Contributions.} (i) A window bound $L(f)\ge 1+\ell\esssup f$ for \emph{every} density, with no symmetry or unimodality assumption, and equality for unimodal $f$ (Lemma~\ref{lem:window}). With an elementary peak--moment inequality (Lemma~\ref{lem:peak}) it gives Theorem~\ref{thm:main}, including uniqueness among all noise laws; masks without a bounded density have infinite leakage factor. Corollary~\ref{cor:moment} extends this to every budget $\E[\phi(|N|)]\le c$ with $\phi$ continuous and strictly increasing: the optimiser is again a centred uniform law. This covers $r$-th moment budgets, and for the variance the minimum is $\log_2(1+\ell/(\sqrt{12}\,\sigma))$. (ii) Gaussian and Laplace masks with the same budget have excess leakage factors larger by $4/\pi$ and $2$. (iii) The closed form~\eqref{eq:main} coincides with Hartley's rule~\cite{Hartley28,RM14}; we explain why this is an analogy with opposite goals and not a capacity result.

\emph{Related work.} Maximal leakage and its formula for continuous channels are due to Issa, Wagner and Kamath~\cite{IWK20}. Issa, Esposito and Gastpar~\cite{IEG23} bound the maximal leakage of noisy iterative algorithms. For i.i.d.\ noise components that are symmetric about $0$ and non-increasing on $[0,\infty)$, their Theorem~6 is a $d$-dimensional upper bound; in one dimension their analysis yields a bound of the form $1+\ell f(0)$ on the leakage factor \cite[Thm.~6 and eqs.~(39)--(44)]{IEG23}. They also show that the uniform law minimises $f(0)$ in this class under a variance constraint \cite[Thm.~7]{IEG23}. Within that class, the variance analogue of~\eqref{eq:main} can thus be obtained from~\cite{IEG23} together with the formula of~\cite{IWK20}, and~\eqref{eq:main} itself after a change of constraint. What is new here, to our knowledge, is the bound for arbitrary densities, uniqueness among all noise laws, and the extension to general cost budgets, including $r$-th moments. The inequality $(\esssup f)^2\operatorname{Var}(N)\ge 1/12$, with equality for uniform laws, is classical~\cite{BC14}; see also~\cite{Roz00}. Lemma~\ref{lem:peak} is its first-moment analogue and an instance of the bathtub principle~\cite[Thm.~1.14]{LL01}. Esposito, Gastpar and Issa~\cite{EGI21} computed the maximal leakage of Laplace and Gaussian noise on a bounded range. Diggavi and Cover~\cite{DC01} found the worst additive noise for communication under a covariance constraint; our problem is a leakage analogue with a first-moment constraint and a fixed input support. Within the class of symmetric densities non-increasing on $[0,\infty)$ and for $c\ge\ell/2$,~\eqref{eq:main} also follows from the $(0,\delta)$-differential-privacy optimum of~\cite[Thm.~3]{GDGK19}, since $L(f)\ge1+\sup_{0\le d\le\ell}\mathrm{TV}(f,f(\cdot-d))$; the $\varepsilon$-differential-privacy optimum~\cite{GV16} answers a different question. The discrete problem with integer-valued noise, including priors that are not uniform, is studied in~\cite{Paa26}; it is not treated here, and no result of~\cite{Paa26} is reproduced.

\section{Model and operational meaning}\label{sec:model}
Let $\ell>0$, $X\sim U[0,\ell]$, and let $N$ have law $\nu$, independent of $X$; $Y=X+N$. For $k\ge1$ let $B_i=[i\ell/k,(i+1)\ell/k)$, $i=0,\dots,k-1$, let $J$ be the index with $X\in B_J$, and let $P_k=\sup_g\Prob(g(Y)=J)$ over measurable guesses $g$. The prior success is $1/k$, so $\Lambda_k=kP_k$ is the multiplicative gain at resolution $\ell/k$. For a density $f$, the essential supremum in~\eqref{eq:L} is that of $u\mapsto f(u)$ over $[y-\ell,y]$, so $L(f)$ depends only on the equivalence class of $f$.

\begin{proposition}\label{prop:op}
(i) If $\nu$ has a density $f$, then $\Lambda_k\le L(f)$ for all $k$, and $\Lambda_{2^j}\uparrow L(f)$ as $j\to\infty$.
(ii) If $\nu$ has no bounded density (e.g., $\nu$ has an atom or a singular part), then $\Lambda_{2^j}\to\infty$.
(iii) If $\nu$ has a density $f$ and $\tilde X$ is independent of $N$ with a law mutually absolutely continuous with Lebesgue measure on $[0,\ell]$, then the maximal leakage is $\mathrm{ML}(\tilde X\to\tilde X+N)=\log L(f)$.
\end{proposition}
We therefore define the leakage factor of any mask as $L(\nu)=\lim_j\Lambda_{2^j}\in[1,\infty]$, which equals $L(f)$ when $\nu$ has a density $f$, and its leakage in bits as $\Lf(\nu)=\log_2 L(\nu)$.

\begin{IEEEproof}
By Fubini, $\Prob(J=i,Y\in E)=\ell^{-1}\int_E\nu(y-B_i)\,dy$, so the joint law has density $\ell^{-1}\nu(y-B_i)$ in $y$ and the MAP rule gives
\begin{equation}\label{eq:Pk}
\Lambda_k=\frac{k}{\ell}\int_{\R}\max_{i}\,\nu(y-B_i)\,dy .
\end{equation}
Splitting each $B_i$ into two halves shows $\max_{\text{child}}\nu(y-\cdot)\ge\frac12\max_{\text{parent}}\nu(y-\cdot)$, so $\Lambda_{2k}\ge\Lambda_k$.

(i) $\nu(y-B_i)=\int_{B_i}f(y-x)\,dx\le\frac{\ell}{k}\esssup_{x\in[0,\ell]}f(y-x)$, hence $\Lambda_k\le L(f)$. Fix $y$ and let $g(x)=f(y-x)$, $x\in[0,\ell]$, which is integrable. Let $a_j(x)$ be the average of $g$ over the dyadic bin of level $j$ containing $x$, so $\frac{k}{\ell}\max_i\nu(y-B_i)=\sup_x a_j(x)$ for $k=2^j$. Under the uniform law on $[0,\ell]$, $a_j=\E[g\mid\mathcal F_j]$ for the dyadic filtration $(\mathcal F_j)$, which generates the Borel sets; by the martingale convergence theorem~\cite[Ch.~4]{Durrett19}, $a_j(x)\to g(x)$ for a.e.\ $x$, so $\liminf_j\sup a_j\ge\esssup g$. With the upper bound, $\sup_x a_j(x)\uparrow\esssup g$ for every $y$, and monotone convergence gives $\Lambda_{2^j}\uparrow L(f)$.

(ii) Let $I$ be a closed interval of length $\ell/k$. For each $y$ with $I\subset(y-\ell,y]$, a set of $y$ of length $\ell-\ell/k$, the sets $y-B_i$ tile $(y-\ell,y]$ by intervals of length $\ell/k$, and $I$ meets at most two of them; so $\max_i\nu(y-B_i)\ge\nu(I)/2$ and, by~\eqref{eq:Pk}, $\Lambda_k\ge\frac{k-1}{2}\nu(I)$. If $\Lambda_{2^j}$ were bounded, there would be $C$ with $\nu(I)\le C\ell2^{-j}$ for every $j$ and every interval $I$ of length $\ell2^{-j}$. Covering an arbitrary interval $I$ by such intervals gives $\nu(I)\le C(|I|+2\ell2^{-j})$, hence $\nu(I)\le C|I|$; so $\nu\le C\cdot\mathrm{Leb}$ and $\nu$ has a density bounded by $C$, a contradiction. By monotonicity, $\Lambda_{2^j}\to\infty$.

(iii) In this part let $Y=\tilde X+N$. Then $P_{\tilde XY}\ll P_{\tilde X}\times P_Y$ with density $f(y-x)/f_Y(y)$ on $\{f_Y(y)>0\}$ (while on $\{f_Y(y)=0\}$ one has $f(y-\tilde X)=0$ $P_{\tilde X}$-a.s.), and the general formula \cite[Thm.~7]{IWK20} gives $\mathrm{ML}(\tilde X\to Y)=\log\int\bigl(\operatorname{ess\,sup}_{P_{\tilde X}}f(y-\tilde X)\bigr)\,dy$. Since $P_{\tilde X}$ and Lebesgue measure on $[0,\ell]$ have the same null sets, the $P_{\tilde X}$-essential supremum equals $\esssup_{x\in[0,\ell]}f(y-x)$ for every $y$, so $\mathrm{ML}(\tilde X\to Y)=\log\int\esssup_{x\in[0,\ell]}f(y-x)\,dy=\log L(f)$.
\end{IEEEproof}

\section{Main result}\label{sec:main}
\begin{lemma}[Window bound]\label{lem:window}
For every probability density $f$ on $\R$, with $M=\esssup f\in(0,\infty]$,
\[
L(f)\ \ge\ 1+\ell M .
\]
Equality holds if $f$ is unimodal, i.e., has a version whose superlevel sets $\{f>t\}$, $t>0$, are intervals.
\end{lemma}
\begin{IEEEproof}
Let $A_t=\{f>t\}$ and $E_t=\{y:|A_t\cap[y-\ell,y]|>0\}$, where $|\cdot|$ is Lebesgue measure. Since $\esssup_{[y-\ell,y]}f>t$ iff $y\in E_t$, the layer-cake formula and Tonelli's theorem (the map $(y,t)\mapsto|A_t\cap[y-\ell,y]|$ is jointly measurable) give
\begin{equation}\label{eq:layer}
L(f)=\int_0^\infty|E_t|\,dt .
\end{equation}
Fix $t<M$, so $|A_t|>0$, and fix $T$ with $|A_t\cap(-\infty,T]|>0$. Let $A'=A_t\cap(-\infty,T]$ and let $b\le T$ be the essential supremum of $A'$, i.e., the largest $b$ with $|A'\cap(b-\varepsilon,b]|>0$ for all $\varepsilon>0$. By the Lebesgue density theorem, almost every point of $A_t$ lies in $E_t$. Every $y\in(b,b+\ell)$ lies in $E_t$, since $[y-\ell,y]\supset(y-\ell,b]$ and $|A'\cap(y-\ell,b]|>0$. As $A'\subset(-\infty,b]$ up to a null set,
\[
|E_t|\ \ge\ |A'\cup(b,b+\ell)|\ =\ |A'|+\ell .
\]
Letting $T\to\infty$ gives $|E_t|\ge|A_t|+\ell$ for all $t<M$. By~\eqref{eq:layer}, $L(f)\ge\int_0^M(|A_t|+\ell)\,dt=\int f+\ell M=1+\ell M$.

If every $A_t$ is an interval (bounded, since $|A_t|\le1/t$), then $E_t$ is an interval of length $|A_t|+\ell$ for $t<M$ and is empty for $t\ge M$, so equality holds in~\eqref{eq:layer}.
\end{IEEEproof}

Lemma~\ref{lem:window} has a practical reading: splitting the noise into separated bumps, which might seem to confuse the adversary, never helps. Whatever its shape, a mask leaks at least as much as a unimodal mask with the same peak height.

\begin{lemma}[Peak--moment inequality]\label{lem:peak}
If $N$ has a density $f\le M$ a.e., then $\E|N|\ge 1/(4M)$, with equality if and only if $f=M\,\mathbf 1_{[-1/(2M),1/(2M)]}$ a.e.
\end{lemma}
\begin{IEEEproof}
Set $b=1/(2M)$ and $g=M\,\mathbf 1_{[-b,b]}$. Since $(|y|-b)(f(y)-g(y))\ge0$ for a.e.\ $y$ and $\int f=\int g=1$, integrating gives $\E|N|\ge\int|y|g(y)\,dy=b/2=1/(4M)$, with equality iff $f=g$ a.e.
\end{IEEEproof}

\begin{theorem}\label{thm:main}
Let $\ell,c>0$. Every noise law $\nu$ with $\E|N|\le c$ satisfies
\[
L(\nu)\ \ge\ 1+\frac{\ell}{4c},
\]
so $\Lf^*(\ell,c)=\log_2(1+\ell/(4c))$ bits, with equality if and only if $\nu=U[-2c,2c]$. The same holds for the maximal leakage $\mathrm{ML}(\tilde X\to\tilde X+N)$ over masks with a density, for every $\tilde X$ as in Proposition~\ref{prop:op}(iii).
\end{theorem}
\begin{IEEEproof}
If $\nu$ has no bounded density, $L(\nu)=\infty$ by Proposition~\ref{prop:op}(ii). Otherwise $\nu$ has a density $f$ with $M=\esssup f<\infty$. Lemma~\ref{lem:peak} gives $M\ge 1/(4\E|N|)\ge1/(4c)$, and Lemma~\ref{lem:window} gives $L(f)\ge1+\ell M\ge1+\ell/(4c)$. Equality forces $M=1/(4c)$ and $\E|N|=c=1/(4M)$, so $f=\frac{1}{4c}\mathbf 1_{[-2c,2c]}$ a.e.\ by Lemma~\ref{lem:peak}. Conversely, this $f$ is unimodal with $M=1/(4c)$, so $L(f)=1+\ell/(4c)$ by Lemma~\ref{lem:window}. The last claim follows from Proposition~\ref{prop:op}(iii).
\end{IEEEproof}

\begin{corollary}[Other moment budgets]\label{cor:moment}
Let $\phi:[0,\infty)\to[0,\infty)$ be continuous and strictly increasing, and let $\phi(0)<c<\lim_{t\to\infty}\phi(t)$. Every mask with $\E[\phi(|N|)]\le c$ satisfies
\[
L(\nu)\ \ge\ 1+\frac{\ell}{2a},
\]
with equality if and only if $\nu=U[-a,a]$, where $a>0$ is the unique solution of $\frac{1}{a}\int_0^a\phi(t)\,dt=c$. In particular, for $\E|N|^r\le c_r$ ($r>0$), the unique optimiser is $U[-a_r,a_r]$ with half-length $a_r=((1+r)c_r)^{1/r}$ and $L(\nu)\ge 1+\ell/(2a_r)$. For $\E N^2\le\sigma^2$ the minimum is $\log_2(1+\ell/(\sqrt{12}\,\sigma))$ bits; under $\operatorname{Var}(N)\le\sigma^2$ the minimum is the same and the optimisers are exactly the translates of $U[-\sqrt3\sigma,\sqrt3\sigma]$.
\end{corollary}
\begin{IEEEproof}
Replace $|y|-b$ in the proof of Lemma~\ref{lem:peak} by $\phi(|y|)-\phi(b)$, where $b=1/(2M)$ and $g=M\,\mathbf 1_{[-b,b]}$. Integrating $(\phi(|y|)-\phi(b))(f(y)-g(y))\ge0$ yields $\E[\phi(|N|)]\ge\int\phi(|y|)g(y)\,dy=\Phi(b)$, where $\Phi(s)=\frac{1}{s}\int_0^s\phi(t)\,dt$, with equality iff $f=g$ a.e. Since $\Phi$ is strictly increasing and $\Phi(b)\le c=\Phi(a)$, we get $b\le a$, i.e., $M\ge1/(2a)$, and the proof of Theorem~\ref{thm:main} applies. Taking $\phi(t)=t^r$ gives $\Phi(s)=s^r/(1+r)$, hence $a=a_r$. For the variance, $L$ is translation-invariant and the centred mask satisfies $\E N^2\le\sigma^2$.
\end{IEEEproof}

\begin{figure}[t]
\centering
\includegraphics[width=\columnwidth]{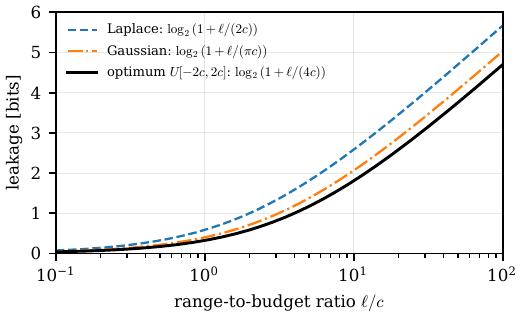}
\caption{Leakage in bits versus $\ell/c$ for the optimal mask (Theorem~\ref{thm:main}) and for Gaussian and Laplace masks with $\E|N|=c$.}
\label{fig:L}
\end{figure}

\emph{Comparison with standard masks.} For unimodal masks, Lemma~\ref{lem:window} gives the exact value $L(f)=1+\ell\esssup f$; cf.~\cite[Lemmas~3--4]{EGI21} for direct computations of the Laplace and Gaussian cases. With $\E|N|=c$, a Gaussian mask has variance $\pi c^2/2$ and peak $1/(\pi c)$, and a Laplace mask has scale $c$ and peak $1/(2c)$:
\[
L_{\mathrm{unif}}=1+\frac{\ell}{4c},\qquad L_{\mathrm{Gauss}}=1+\frac{\ell}{\pi c},\qquad L_{\mathrm{Lap}}=1+\frac{\ell}{2c}.
\]
The excess $L-1$ of the Gaussian and Laplace masks is $4/\pi\approx1.27$ and $2$ times the optimal excess. Under a variance budget the three values are $1+\ell/(\sqrt{12}\sigma)$, $1+\ell/(\sqrt{2\pi}\sigma)$ and $1+\ell/(\sqrt2\sigma)$. For $c\gg\ell$,~\eqref{eq:main} is $\Lf^*\approx\ell/(4c\ln2)$ bits, so doubling the budget roughly halves the leakage. For $c\ll\ell$ it grows like $\log_2(\ell/(4c))$. Fig.~\ref{fig:L} shows the three curves.

\begin{remark}[Discrete counterpart]\label{rem:discrete}
For an input uniform on $m$ equally spaced points spanning $[0,\ell]$ and noise restricted to the input's lattice, the exact optimum is $mV_m^*=1+(m-1)h^*$, with $h^*=(r+1-c')/(r+1)^2$ for the budget $c'=c(m-1)/\ell$ in lattice units~\cite[Thm.~5]{Paa26}. Since $r\sim 2c'$ as $c'\to\infty$, $h^*\sim1/(4c')$ and $mV_m^*\to1+\ell/(4c)$ as $m\to\infty$, consistent with Theorem~\ref{thm:main}. The window bound (Lemma~\ref{lem:window}) plays the role of the discrete sumset step of~\cite{Paa26}. We do not use the discrete result, and nothing here depends on it.
\end{remark}

\emph{Numerical checks.} For $\ell=1$, direct quadrature of~\eqref{eq:L} gave $1.83334$, $2.06103$ and $2.66666$ for the uniform, Gaussian and Laplace masks at $c=0.3$, against $1.83333$, $2.06103$ and $2.66667$. For six random non-unimodal Gaussian mixtures, $L(f)$ exceeded $1+\ell\esssup f$ in every case, in some by a wide margin (e.g., $3.22$ versus $2.19$), as Lemma~\ref{lem:window} predicts. The gains $\Lambda_{2^j}$ of Proposition~\ref{prop:op} increased towards $L(f)$, e.g., to $2.653$ at $k=256$ for the Laplace mask ($L=2.667$).

\section{Discussion}\label{sec:disc}
\emph{A Hartley-type law.} Hartley's rule $\log_2(1+A/\Delta)$ counts the amplitude levels in $[-A,A]$ that can be distinguished at precision $\pm\Delta$~\cite{Hartley28,RM14}. Rioul and Magossi~\cite{RM14} showed that it coincides with Shannon's formula: it is the capacity of the additive channel with $|X|\le A$ and noise uniform on $[-\Delta,\Delta]$, exactly so when $A/\Delta$ is an integer (the output can then be made uniform). With $A=\ell/2$ and $\Delta=2c$ we have $A/\Delta=\ell/(4c)$, so the minimal leakage~\eqref{eq:main} is Hartley's rule evaluated at the optimal mask. The analogy reverses the goals. In Hartley's and Shannon's setting the noise is given and the input is designed to maximise the reliable rate. Here the input range is given and the noise is designed to minimise single-shot leakage. Equation~\eqref{eq:main} is therefore neither a coding theorem nor a capacity formula. It says that under an absolute-moment budget the best a defender can do is to leave the adversary Hartley's count $1+\ell/(4c)$ of effectively distinguishable levels. Indeed, under the optimal mask the posterior of $X$ given $Y$ is uniform on $[Y-2c,Y+2c]\cap[0,\ell]$, and $L=(\ell+4c)/(4c)$ is the length of the output range divided by the width of the noise.

\emph{Other criteria.} The optimal noise has bounded support, so it gives no $\varepsilon$-differential privacy guarantee, while the Laplace noise that does doubles the excess leakage factor; the two criteria answer different questions.

\emph{Limitations.} The model has a single release, independent additive noise, a one-guess adversary, and one dimension. In $\R^d$ ($d\ge2$) the window step becomes a Brunn--Minkowski bound $\int_0^M(|A_t|^{1/d}+|S|^{1/d})^d\,dt$, where $A_t=\{f>t\}$, whose integrand is strictly concave in $|A_t|$ (for $|S|>0$) rather than affine as in $d=1$; this decouples peak minimisation from the level-set lower bound, and the optimal mask for a given secret shape $S$ remains open. The leakage factor~\eqref{eq:L} depends on the secret only through its support. Optimal noise for non-uniform priors under the Bayes criterion is known only in discrete special cases, with integer-valued noise~\cite{Paa26}.

\section*{Acknowledgment}
The problem and the research direction are the author's. AI tools (Grok, Grok Bot, and Gemini Neon) were used to draft and edit the text of all sections (I--IV), to develop and structure the proofs of Proposition~1, Lemmas~1--2, Theorem~1 and Corollary~1, to search and check the literature (including checking the theorem, lemma and equation numbers cited from~\cite{IWK20,IEG23,EGI21} against the sources), and to write the Python scripts behind Fig.~1 and the numerical checks in Section~III. The author remains fully responsible for the accuracy of all statements, proofs, and numerical results.

\end{document}